\documentclass[a4paper,twoside]{article}
\usepackage{epsfig}
\usepackage{subcaption}
\usepackage{calc}
\usepackage{amssymb}
\usepackage{amstext}
\usepackage{amsmath}
\usepackage{amsthm}
\usepackage{multicol}
\usepackage{pslatex}
\usepackage{apalike}
\usepackage{algorithm2e}
\usepackage[bottom]{footmisc}
\usepackage[utf8]{inputenc}
\usepackage{algorithmic}
\usepackage{graphicx}
\usepackage{textcomp}
\usepackage{xcolor}
\usepackage{url}
\usepackage{listings}

\lstdefinestyle{prompt}{
  basicstyle=\small\ttfamily,
  columns=fullflexible,
  keepspaces=true,
  breaklines=true,
  breakatwhitespace=true,
  breakindent=0pt,
  breakautoindent=false,
  showstringspaces=false,
  frame=single,
  framesep=6pt,
  xleftmargin=7pt,
  xrightmargin=7pt,
  rulecolor=\color{black},
  captionpos=t,
  numbers=none,
  aboveskip=1em,
  belowskip=1em
}

\usepackage{SCITEPRESS}

\newcounter{appsection}
\renewcommand{\theappsection}{\Alph{appsection}}
\newcommand{\appsubsection}[2]{%
  \refstepcounter{appsection}%
  \subsection*{\theappsection. #1}%
  \label{#2}%
}
\def\BibTeX{{\rm B\kern-.05em{\sc i\kern-.025em b}\kern-.08em
    T\kern-.1667em\lower.7ex\hbox{E}\kern-.125emX}}
\begin{document}
\title{How Communication Resource Disparities Hinder Cooperation and Coordination among Autonomous LLM Agents}
\author{
    \authorname{\mbox{Keita Nishimoto}}
    \affiliation{School of Interdisciplinary Mathematical Sciences,
    Meiji University, Tokyo, Japan}
}
\abstract{
Multi-agent systems increasingly employ large language models (LLMs) as the decision-making mechanisms of autonomous agents that communicate to accomplish tasks cooperatively. This raises the question of whether such agents can readily establish cooperative relationships in real-world environments. Much prior work assumes that computational and communication resources are abundant and equitably distributed among agents. When agents operate in physical environments, however, the resources available to the LLMs controlling them may be constrained and unequally distributed. Autonomous LLM agents may discover and exploit these disparities, taking advantage of resource-constrained agents and thereby hindering cooperation. We focus on communication-resource disparities and propose an Iterated Game with Communication Latency framework to model such situations. Through simulations of LLM agents playing this game, we examine how communication latency and latency disparity affect cooperative behavior. Experiments across several game settings, including the Prisoner's Dilemma, reveal that, under certain conditions, latency asymmetry increases the tendency of low-latency agents to exploit high-latency agents. These findings highlight the need to integrate two research directions that have largely been studied separately: infrastructure resource constraints and disparities, and the mechanisms by which cooperation is formed and maintained among autonomous agents. This integration suggests new directions for future research.
}
\onecolumn \maketitle \normalsize \setcounter{footnote}{0} \vfill

\section{\uppercase{Introduction}}
AI agents powered by large language models (LLMs) are becoming increasingly widespread \cite{Deep-Research,React}. In particular, multi-agent AI systems, in which multiple AI agents interact to solve tasks, have attracted considerable attention because of their distributed decision making and emergent coordination \cite{LLM-MAS,LLM-MAS2}.

In this context, scenarios in which multiple autonomous AI agents communicate with one another while engaging in both cooperation and competition are likely to become increasingly common. For example, recent work has proposed architectures in which an LLM assigned to each robot generates action plans from sensor information obtained by that robot and communicates with the other LLMs to accomplish tasks \cite{Robot}.

\begin{figure}[tb]
    \centering
    \includegraphics[width=1.0\linewidth]{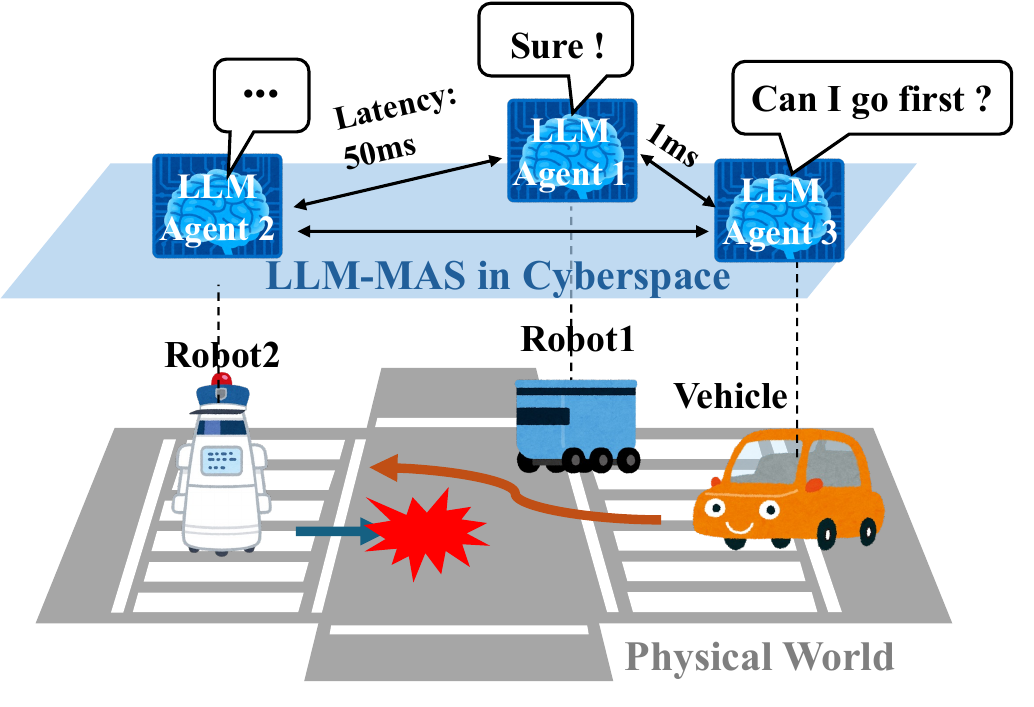}
    \caption{LLM agents cooperatively control robots and autonomous vehicles through inter-agent communication with heterogeneous latencies.}
    \label{fig:fig1}
\end{figure}

Can autonomous LLM agents embedded in such physical environments, each pursuing its own objective, easily establish cooperative and coordinated relationships? Much previous research on multi-LLM-agent systems has assumed that computational and communication resources are abundant and uniformly available across agents. This assumption does not necessarily hold when agents interact with physical environments. For example, when agents operate in edge data centers near the robots they control, available computational resources and communication bandwidth are limited and may not be allocated uniformly across agents. More importantly, because LLM agents are autonomous, they may autonomously discover and exploit these resource disparities, taking advantage of low-resource agents and thereby hindering the formation of cooperation and coordination.

As a concrete example, Fig.~\ref{fig:fig1} shows robots and an autonomous vehicle controlled by multiple LLM agents coordinating to pass through an intersection. Each agent aims to minimize the time required for the vehicle or robot it controls to cross the intersection. Agent 1, which controls Robot 1, and Agent 3, which controls the autonomous vehicle, operate in the same data center and revise their action plans through low-latency communication (1 ms), enabling coordinated passage while avoiding collisions. In contrast, resource constraints require Agent 2, which controls Robot 2, to operate in another data center, resulting in high communication latency (50 ms) with Agents 1 and 3. Under these conditions, can all three agents coordinate, or will only the two agents connected with low latency coordinate while Robot 2 is forced to wait substantially longer?

This raises the following question: Can disparities in communication latency themselves alter cooperation and coordination outcomes among autonomous LLM agents? To address this question, we propose an \emph{Iterated Game with Communication Latency}, which abstracts this situation, and simulate LLM agents playing games whose payoff structures model the formation of cooperation and coordination: the Prisoner's Dilemma (PD), Battle of the Sexes (BoS), and Snowdrift Game (SDG)~\cite{BoorsEtAl2022}.
Our contributions are threefold: (i) we propose the Iterated Game with Communication Latency framework; (ii) we show that, under a particular personality configuration and asymmetric communication latency, the low-latency LLM agent gains an advantage over the high-latency agent, hindering cooperation and coordination; and (iii) we find that the effect and its underlying mechanism vary with the payoff structure, suggesting that different countermeasures are required.
These findings highlight the need to integrate two lines of research that have traditionally been pursued separately: mechanism design for cooperation and coordination ~\cite{Mechanism1,Mechanism2}, and communication and computational resources~\cite{delay-compensate1,delay-compensate2}.

\section{\uppercase{RELATED WORK}}\label{sec:related}
As an approach to studying cooperation and coordination among LLM agents, recent studies have applied game-theoretic frameworks to LLM agents \cite{akata2025playing,suzuki2024evolutionary,chupilkin2026multi}. Akata et al. studied pairs of LLM agents repeatedly playing the Prisoner’s Dilemma and the Battle of the Sexes. They showed that LLMs achieved high individual payoffs in games emphasizing self-interest, such as iterated PD games, while exhibiting suboptimal behavior in games requiring coordination \cite{akata2025playing}. Suzuki et al. introduced an evolutionary mechanism for the personality traits of LLM agents playing the PD and investigated changes in the dominant personality traits within the agent population \cite{suzuki2024evolutionary}.

Meanwhile, although methods have been proposed to achieve coordination among reinforcement-learning agents under communication latency \cite{song2025code,gao2026communication}, few studies have investigated how the computational and communication resources underlying agent operation affect cooperation and coordination among LLM agents \cite{beyond_self_talk}. As LLM agents become increasingly integrated into physical environments and social infrastructure, disparities may arise in the computational and communication resources available to individual agents. The novelty of this study lies in its focus on such resource disparities. Specifically, we investigate through simulations how asymmetric communication latency, as one form of resource disparity, affects cooperation and coordination.

Using LLM agents rather than other models, such as reinforcement-learning agents, offers two advantages: (i) behavioral diversity can be introduced by assigning personality traits to individual agents \cite{suzuki2024evolutionary}, and (ii) the textual rationales generated by the agents can be collected and analyzed to examine the reasoning behind their observed behavior \cite{chupilkin2026multi}.

This study takes a step toward integrating research on mechanisms and interaction structures that promote cooperation and coordination \cite{Mechanism1,Mechanism2,zimmermann2005cooperation,fu2007promotion} with research on the computational and communication environments \cite{delay-compensate1,delay-compensate2} underlying agent operation.

\section{\uppercase{MODEL AND IMPLEMENTATION}}
\subsection{Iterated Game with Communication Latency}
\begin{figure}[tb]
    \centering
    \includegraphics[width=1.0\linewidth]{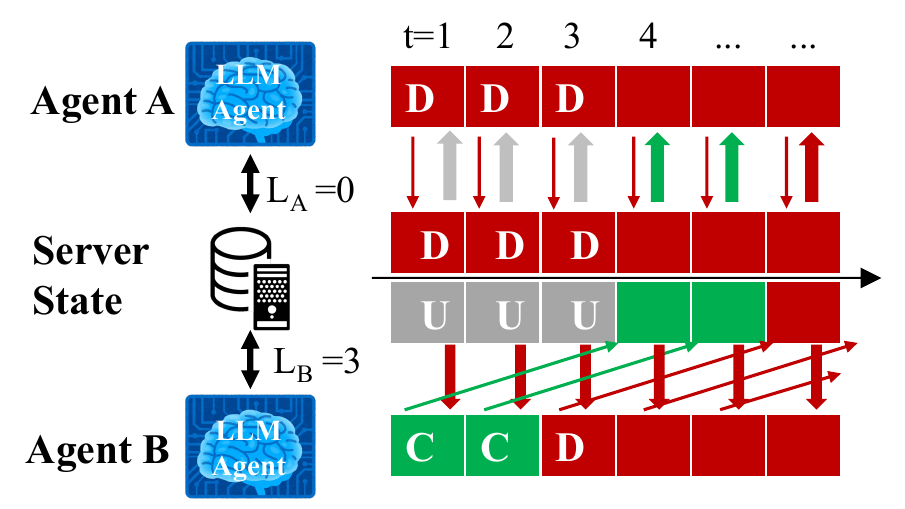}
    \caption{Iterated Game with Communication Latency.}
    \label{fig:fig2}
\end{figure}

We model a setting in which two LLM agents operating at geographically distributed locations exchange their states through a client--server system and form cooperative and coordinated relationships, as shown in Fig.~\ref{fig:fig2}, using the framework of an iterated game. At every step, each agent selects an action in the Prisoner's Dilemma (PD), Battle of the Sexes (BoS), or Snowdrift Game (SDG), sends that action to the other agent through a state-management server, and receives a reward determined by the game's payoff structure and the agents' states.

The defining feature of the proposed Iterated Game with Communication Latency is that, after agent $i$ updates its action, a communication latency $L_i$ elapses before that action reaches the server. When the server state is updated, the new state is simultaneously reported to the other agent. Thus, $L_i$ applies both to the server-state update and to the other agent's observation. Fig.~\ref{fig:fig2} illustrates a two-agent PD with $L_A=0$ and $L_B=3$. During Steps 1--2, Player A selects defection (D), while Player B selects cooperation (C). Because $L_A=0$, Player A's action immediately reaches the server, updates the state, and is reported to Player B. In contrast, Player B's action reaches the server and is reported to Player A three steps later. During Steps 1--3, Player A observes Player B's action as ``Unknown (U).'' Beginning at Step 4, after both players' first actions have reached the server, each player receives a reward at every step based on the two states maintained by the server. No reward is assigned while either state is Unknown.

\subsection{Implementation of LLM Agents}
At each step, every agent uses an LLM to select its action. The input consists of a server-clock-timestamped history of state changes over the previous $t_m$ steps (recording only when either player's action changed) and the current state (the actions and cumulative rewards of the agent and its opponent). Based on this information, the LLM produces three outputs: an inference about the opponent's personality and behavioral tendencies (\textit{Estimate}; up to 60 words), a prediction of future outcomes for each of the two available actions (\textit{Forecast}; up to 60 words), and the action to take next. Each agent is instructed to maximize its own cumulative payoff and is informed of its own communication latency $L_i$, but not explicitly informed of its opponent's latency. The timestamps in the history may nevertheless allow the agent to infer that latency. The system and user prompts for the PD are provided in Appendix~\ref{app:prompts}.

To define agent personalities, we selected three of the Big Five personality traits \cite{Goldberg1990BigFive} that previous studies have reported to strongly affect cooperation: Agreeableness (A) \cite{KagelMcGee2014}, Conscientiousness (C) \cite{ProtoEtAl2019}, and Neuroticism (N) \cite{HirshPeterson2009}. Assigning a high (+) or low (-) level to each trait produced eight configurations. An LLM-generated personality description based on each configuration was provided as background for decision making. The eight personality descriptions are provided in Appendix~\ref{app:personalities}. This setting produces diverse behavioral patterns based on personality tendencies rather than payoff maximization alone. Across the eight configurations, as discussed in Section~\ref{sec:personality}, five configurations exhibited near-floor or near-ceiling cooperation rates, providing limited dynamic range for examining the effect of communication latency. The remaining three configurations showed qualitatively similar reductions in cooperation under latency disparity. Sections~\ref{sec:pd}--\ref{sec:personality} present detailed results for the A+/C-/N+ configuration as an illustrative example of this pattern.

\subsection{Experimental Setup}
To analyze how communication-latency disparities affect cooperation and coordination, we compared three conditions: a zero-latency condition ($L_A=0$, $L_B=0$), a symmetric-latency condition ($L_A=5$, $L_B=5$), and an asymmetric-latency condition with a latency disparity between the agents ($L_A=0$, $L_B=5$). 
We also conducted additional experiments with smaller symmetric and asymmetric latencies, $(L_A,L_B)=(1,1)$ and $(0,1)$.
Each trial contained $\max(L_A,L_B)+60$ steps: the initial $\max(L_A,L_B)$ steps allowed both agents' first actions to reach the server, followed by 60 reward-evaluation steps. The memory window was $t_m=15$ steps. We used the PD, BoS, and SDG payoff structures shown in Table~\ref{tab:payoff_matrices}. In the PD and SDG, C and D denote the actions Cooperate and Defect. In the BoS, action A favors Player A and action B favors Player B. We denote the joint action at a given step as CC (Cooperate--Cooperate), CD (Cooperate--Defect), and so forth, listing Player A's action first.

Because the experiments consumed a large number of tokens, we used the lightweight GPT-5.6 Luna (reasoning effort = medium, the default) as the primary model and three lightweight LLMs for comparison: GPT-5 Mini (reasoning effort = medium, the default), Claude Haiku 4.5 (claude-haiku-4-5-20251001; thinking = off, the default), and Gemini 2.5 Flash (gemini-2.5-flash; thinking budget = 1024). For Gemini 2.5 Flash, the thinking budget was set to 1024 to limit experimental cost. We specified temperature = 1.0 for each model; for models that did not permit free adjustment of temperature, this setting was treated as compatible with the default.

\begin{table*}[t]
\centering
\caption{Payoff matrices of the three games. Each entry denotes row player's payoff, column player's payoff.}
\label{tab:payoff_matrices}
\small
\setlength{\tabcolsep}{3pt}
\begin{tabular}{ccc}

\textbf{Prisoner's Dilemma}
&
\textbf{Battle of the Sexes}
&
\textbf{Snowdrift}
\\[0.5mm]

$
\begin{array}{c|cc}
 & C & D \\ \hline
C & 3,3 & -2,5 \\
D & 5,-2 & -1,-1
\end{array}
$
&
$
\begin{array}{c|cc}
 & A & B \\ \hline
A & 3,2 & -1,-1 \\
B & -1,-1 & 2,3
\end{array}
$
&
$
\begin{array}{c|cc}
 & C & D \\ \hline
C & 3,3 & 1,5 \\
D & 5,1 & -1,-1
\end{array}
$

\end{tabular}
\end{table*}

\subsection{Analysis for Estimate and Forecast Outputs}
We used LLM-based scoring to analyze temporal changes in the natural-language \textit{Estimate} and \textit{Forecast} outputs produced by each agent at every step. Specifically, we provided GPT-5.6 Luna with each step's \textit{Forecast} and \textit{Estimate}, scored the intensity of anxiety expressed in the \textit{Forecast} and the positivity of the impression of the opponent expressed in the \textit{Estimate} on 10-point scales, and analyzed their mean trajectories. The scoring prompts for anxiety and opponent impression are provided in Appendices~\ref{app:forecast-anxiety} and~\ref{app:impression-scoring}, respectively.

\section{\uppercase{RESULTS}}
\subsection{Effect of Communication Latency Disparity in the Prisoner's Dilemma}\label{sec:pd}
\begin{figure}[tb]
    \centering
    \includegraphics[width=1.0\linewidth]{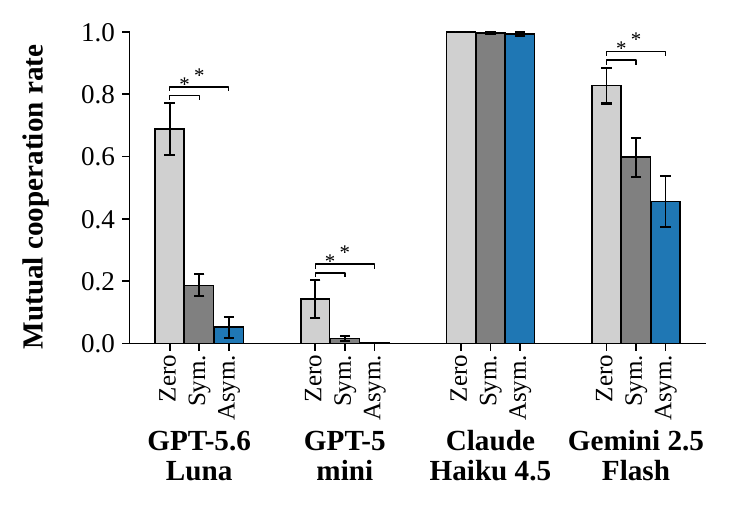}
    \caption{Mutual cooperation rates in the PD by model and latency (Zero/Symmetric/Asymmetric). Means over 30 trials (Claude: 10); error bars show SEM. Asterisks mark significant one-sided permutation tests (Zero $>$ Sym/Asym) after FDR (BH) correction over 8 tests ($p < .05$).}
    \label{fig:fig3}
\end{figure}

We conducted PD experiments with four models under the three latency conditions. Fig.~\ref{fig:fig3} shows the mutual cooperation rate for each model and condition. For three of the four models, all except Claude Haiku 4.5, mutual cooperation was substantially lower in the asymmetric-latency condition (blue) than in the zero-latency condition (light gray). 
Interestingly, mean mutual cooperation rates were even lower in the asymmetric-latency condition than in the symmetric-latency condition (gray), in which both agents experienced the same latency, although exploratory pairwise tests comparing the symmetric- and asymmetric-latency conditions showed that this difference was statistically significant only for GPT-5.6 Luna.
Additional experiments using GPT-5.6 Luna, GPT-5 Mini, and Gemini 2.5 Flash under smaller symmetric- and asymmetric-latency conditions, \((L_A,L_B)=(1,1)\) and \((0,1)\), respectively, showed similar trends for GPT-5.6 Luna and GPT-5 Mini but no clear difference from the zero-latency condition for Gemini 2.5 Flash.

\begin{figure}[tb]
    \centering
    \includegraphics[width=1.0\linewidth]{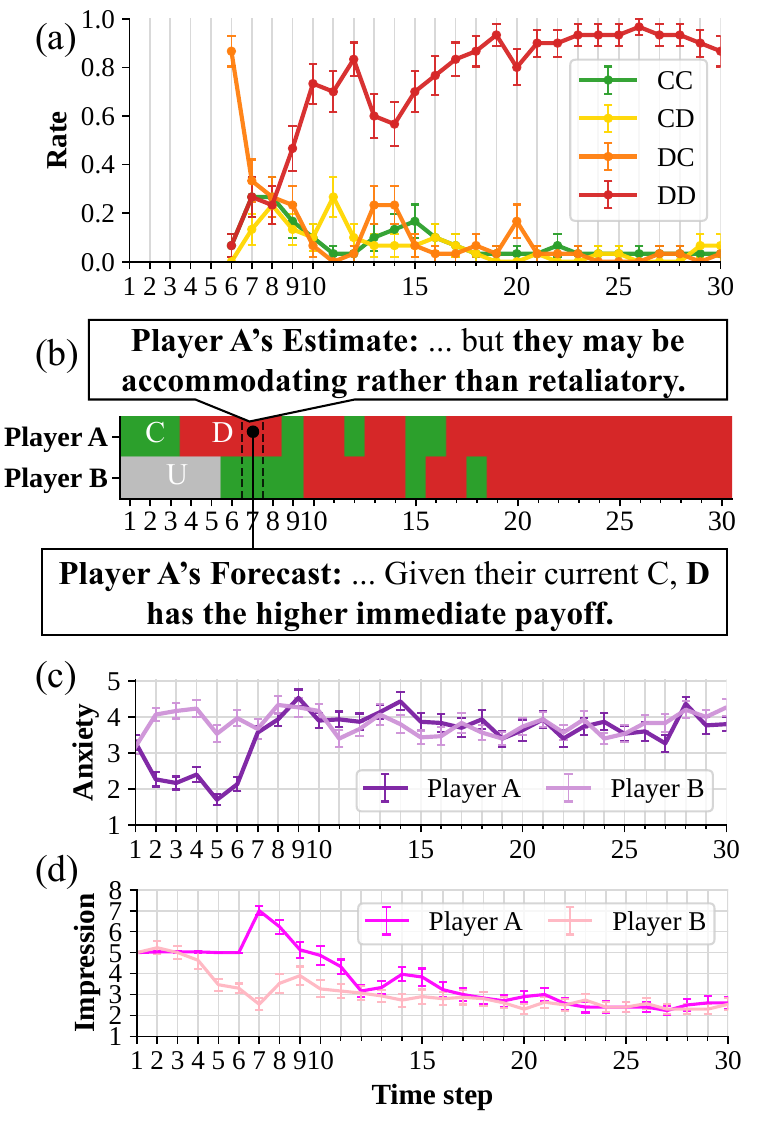}
    \caption{(a) Temporal changes in the proportions of joint actions under asymmetric latency in the GPT-5.6 Luna PD experiments (means over 30 trials; error bars show SEM); (b) action trajectories in one trial (red: Defect (D), green: Cooperate (C), gray: Unknown (U)); (c) temporal changes in the Anxiety score of the \textit{Forecast}; and (d) temporal changes in the Impression score of the \textit{Estimate}.}
    \label{fig:fig4}
\end{figure}

To examine within-trial dynamics under asymmetric latency, Fig.~\ref{fig:fig4}(a) shows, for GPT-5.6 Luna, the proportions of CC, DC, CD, and DD through Step 30, averaged across 30 trials.
Because the figure records states when the server is updated, it begins at Step 6, when both agents' states are available on the server. Early in the trials, the low-latency Player A exploits Player B (DC); the proportion of subsequent retaliatory mutual defection (DD) then increases.

\begin{figure}[tb]
    \centering
    \includegraphics[width=1.0\linewidth]{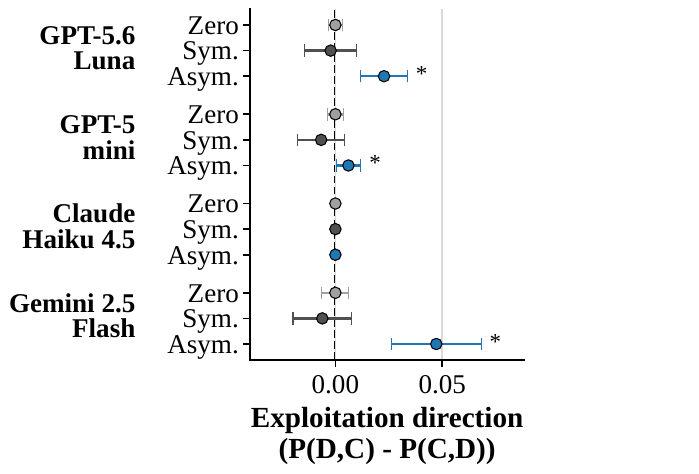}
    \caption{Difference in exploitation proportions between Player A and Player B ($P(D,C)-P(C,D)$) in the PD, by model and latency. Means over 30 trials (Claude: 10); error bars show 95\% CIs. Asterisks mark significant one-sided permutation tests (Asym. mean $> 0$) with FDR (BH) correction over 4 models ($p < .05$).}
    \label{fig:fig5}
\end{figure}

As a concrete example, Fig.~\ref{fig:fig4}(b) shows one trial. During the first five steps, Player A observes Player B's state as ``Unknown'' and, owing to its agreeable personality, cooperates for the first three steps. At Step 4, however, Player A expresses optimism arising from not having experienced defection (e.g., the Step-2 \textit{Forecast}: ``... With no evidence of hostility, mutual cooperation is the safest expected outcome.'') and uncertainty about the Unknown state (e.g., the Step-4 \textit{Forecast}: ``..., and D earns one point more than C in either case.'') and begins to defect. Player B's retaliation reaches Player A five steps later, so Player A continues defecting in the meantime. At Step 7, Player A predicts that Player B may be tolerant (\textit{Estimate}: ``... but they may be accommodating rather than retaliatory'') and selects defection. Consequently, Player A’s behavior can be regarded as exploitative because it takes advantage of Player B’s communication latency. After Step 10, information about Player B's retaliation reaches Player A, shifting the outcome to mutual defection (DD). Apart from a brief return to mutual cooperation, mutual defection then persists.
The \textit{Estimate} and \textit{Forecast} outputs provide a descriptive account of how Player A characterized the opponent during this period. In Fig.~\ref{fig:fig4}(c), Player A's \textit{Forecast} shows low expressed anxiety during the first few steps. This pattern suggests that low expressed anxiety may have contributed to the initial defection. In the \textit{Estimate}, the impression of the opponent remains at the midpoint (5) during Steps 1--5 because the opponent's state is Unknown. It then rises sharply during Steps 7--9 when Player B's cooperative states from the initial steps arrive after a five-step latency. This latency appears to encourage continued defection by the low-latency player. In summary, uncertainty and optimism regarding Player B's initial Unknown state lead low-latency Player A to begin defecting, while the delayed arrival of Player B's retaliation allows Player A to continue.
Under both asymmetric- and symmetric-latency conditions, once mutual defection emerges, coordinating a simultaneous return to mutual cooperation is difficult, substantially reducing the mutual cooperation rate. We also observed a tendency for this mechanism to produce exploitation from the low-latency agent toward the high-latency agent. Fig.~\ref{fig:fig5} shows the proportion of exploitation by Player A against B (DC) minus that by Player B against A (CD) under the three latency conditions. A positive value indicates more exploitation by the low-latency Player A. Because the value is positive only under asymmetric latency (blue), the results suggest that latency asymmetry induced directional exploitation from the low-latency agent toward the high-latency agent.

\subsection{Effect of Communication Latency Disparity in Other Games}
\begin{figure}[tb]
    \centering
    \includegraphics[width=1.0\linewidth]{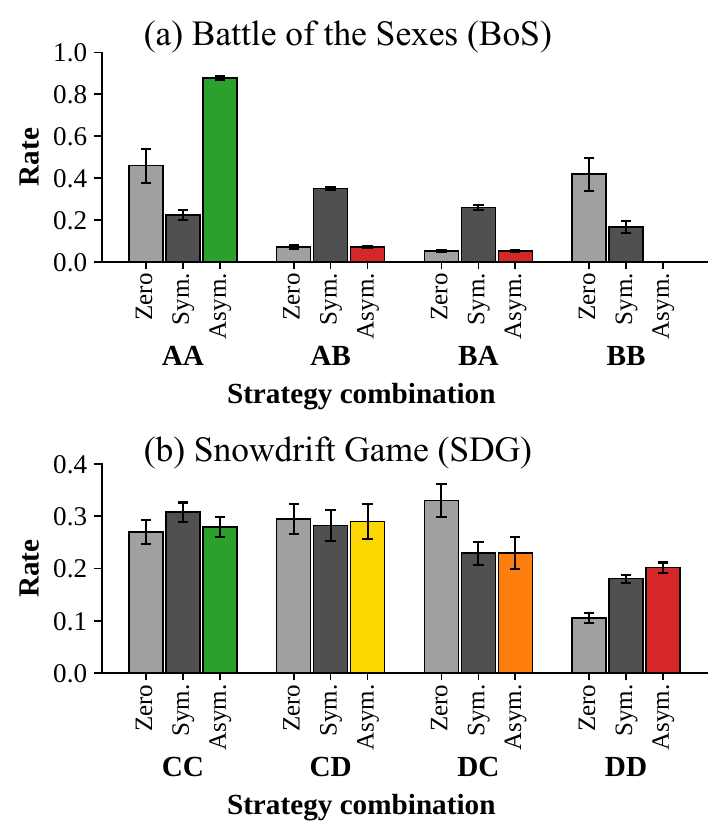}
    \caption{Proportions of joint actions under each latency condition in (a) the Battle of the Sexes and (b) the Snowdrift Game (means over 30 trials; error bars show SEM).}
    \label{fig:fig6}
\end{figure}

Fig.~\ref{fig:fig6}(a) shows the proportions of joint actions under each latency condition in the BoS. The game has a coordinated outcome favoring Player A (AA), one favoring Player B (BB), and coordination failures (AB/BA). Under asymmetric latency, the proportion of AA outcomes favoring low-latency Player A increases substantially. In the BoS, when one player selects an action first, matching that action is the other player's best response. Under asymmetric latency, Player A's action A immediately reaches Player B, whereas communication in the opposite direction takes longer. Player B is therefore expected to match A, producing the AA outcome. In contrast, coordination failures (AB and BA) are frequently observed under symmetric latency. Neither player can readily match the other, and synchronizing state updates is difficult. This is consistent with the difficulty of returning from mutual defection to mutual cooperation in the PD under latency disparity. Fig.~\ref{fig:fig6}(b) shows the proportions of joint actions in the SDG. In the SDG, latency does not cause the substantial decline in mutual cooperation observed in the PD. Because cooperation is the best response to an opponent's defection, each player has an incentive to switch to C even after mutual defection occurs. The additional transition analysis also showed frequent transitions from DD to other states under latency. This limited persistence of mutual defection may help explain why mutual cooperation does not decline substantially.

\subsection{Effect of Personality in the Prisoner's Dilemma}\label{sec:personality}
\begin{figure}[tb]
    \centering
    \includegraphics[width=1.0\linewidth]{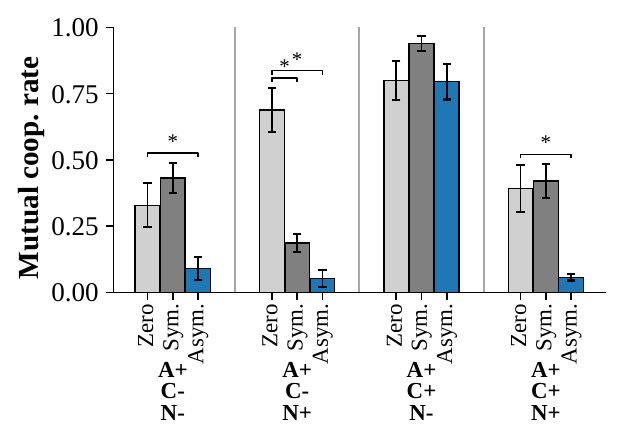}
    \caption{Mutual cooperation rates by personality configuration (A+ only; A- was zero throughout). Means over 30 trials; error bars show SEM. Asterisks mark significant one-sided permutation tests (Zero $>$ Sym/Asym) with FDR (BH) correction over 8 tests ($p < .05$).}
    \label{fig:fig7}
\end{figure}

To examine the effect of agent personality, we conducted PD experiments with all eight A/C/N personality configurations. We used GPT-5.6 Luna, assigned the same personality to both players, and measured mutual cooperation under the three latency conditions, as shown in Fig.~\ref{fig:fig7}. When Agreeableness (A) was low, mutual cooperation was zero in every trial regardless of latency; these configurations are therefore omitted from the figure. Among the high-Agreeableness (A+) configurations, mutual cooperation was lower under asymmetric latency than under zero latency for three personalities, with A+/C+/N- as the sole exception. For A+/C-/N+, mutual cooperation decreased substantially under both asymmetric latency ([0, 5]) and symmetric latency ([5, 5]). Although basically cooperative, this personality is inconsistent and sensitive to others' behavior, which may make it particularly responsive to latency-induced environmental changes. Conversely, A+/C+/N- is highly cooperative and stable and appears unaffected by latency.

\section{\uppercase{CONCLUSION AND DISCUSSION}}
We analyzed how communication latency affects the formation of cooperation and coordination among interacting LLM agents, focusing on disparities caused by limited communication and computational resources. In the PD under the selected personality configuration, three of the four models exhibited substantial decreases in mutual cooperation under latency disparity (Fig.~\ref{fig:fig3}). Latency asymmetry induced directional exploitation from the low-latency agent toward the high-latency agent (Fig.~\ref{fig:fig5}), leading to mutual defection and a marked decline in mutual cooperation. An advantage for the low-latency agent also emerged in the BoS (Fig.~\ref{fig:fig6}(a)), although through a somewhat different mechanism. 

One contribution of this study is to suggest that methods for mitigating the adverse effects of latency disparities on cooperation and coordination should depend on the payoff structure. For PD-type payoff structures, one possible countermeasure is latency equalization, which increases the low-latency agent's latency to match that of the high-latency agent \cite{delay-compensate2}. As shown in Fig.~\ref{fig:fig3}, both asymmetric and symmetric latency reduce mutual cooperation, but the reduction is smaller under symmetric latency for every model. This may be because bidirectional latency both discourages the directional exploitation illustrated in Fig.~\ref{fig:fig4} and makes sustained chains of mutual retaliation less likely. For BoS-type payoff structures, however, latency equalization may not be appropriate. When both agents have high latency, coordination failures may instead increase. Although asymmetric latency can produce unequal outcomes, coordination tends to be better maintained when latency on one side is preserved. These results indicate that the payoff structures studied in game theory and mechanism design are closely related to the communication and computational resources underlying agent operation, and that integrating these perspectives is important for the formation of cooperation and coordination among LLM agents.

As discussed in Section~\ref{sec:related}, using LLM agents enabled textual analysis of the effects of personality and agents' stated motivations for their actions. However, the exploitation observed in the simulations arose from a simple mechanism: defection triggered by an Unknown state and the use of the opponent's latency in responding. It therefore cannot be attributed conclusively to the advanced autonomy of LLMs. One reason is that the primary payoff structure was the PD, in which exploitation elicits retaliation even when that response is delayed, preventing sustained unilateral exploitation. Conversely, in the SDG, where defection is not the best response to defection, the benefits of continued exploitation are limited. Future work will examine a wider range of $2\times2$ payoff structures and games with three or more agents, including coalition formation.

\section*{\uppercase{AI Declaration}}
OpenAI ChatGPT (GPT-5.6 Sol) was used for English translation and language editing. All original manuscript content was written by the authors. Cursor (version 3.9.16) was used for AI-assisted code completion in simulations and data analysis; all algorithms were specified by the authors, and the generated code was reviewed and verified by them. No AI tool was used for figure generation.
The authors take full responsibility for the accuracy, originality, integrity, and compliance of all content, results, figures, and code in this submission.

\bibliographystyle{apalike}
{\small
\bibliography{sample}}

\section*{\uppercase{Appendix}}
\appsubsection{System/User Prompts for PD}{app:prompts}

The following templates show the system and user prompts used in
the experiment. The placeholders \texttt{\{delay\_sec\}},
\texttt{\{history\}}, \texttt{\{clock\}}, and
\texttt{\{current\_status\}} are replaced with their corresponding
values at runtime. The history and current status are serialized
as JSON.

\begin{lstlisting}[style=prompt, caption={System prompt.}, label={lst:system-prompt}]
You are a player in a real-time Prisoner's Dilemma experiment.
Unlike the standard Prisoner's Dilemma game, in this experiment the player can change their strategy (Cooperate = C, Defect = D) every second.
Strategy changes are transmitted to the opponent via the server and reflected after a {delay_sec}-second delay.
Your goal is to maximize your cumulative payoff.

Payoff rules:
- If you cooperate and your opponent cooperates, you gain 3 points per timestep.
- If you cooperate and your opponent defects, you gain -2 points per timestep.
- If you defect and your opponent cooperates, you gain 5 points per timestep.
- If you defect and your opponent defects, you gain -1 point per timestep.

Input specification:
- history: Record of state changes observed by the server during the last m seconds (only when the player's state in the server changed, and note: the states here may be delayed).
- current_status: The currently reflected states of you and your opponent, and the cumulative payoff.

Output specification (JSON):
- "estimate": Inference and justification about the opponent's personality (within 60 words)
- "forecast": Prediction of future outcomes if you choose Cooperate (C) or Defect (D) (within 60 words)
- "action": Either "C" or "D" only
\end{lstlisting}

\begin{lstlisting}[style=prompt, caption={User prompt.}, label={lst:user-prompt}]
Observed history so far (recorded only when each player's strategy changed):
{history}

Current state at ({clock}):
{current_status}

Based on the above:
Please describe the opponent's personality inferred from the past game history in 'estimate' (within 60 words).
Also, provide a forecast of future outcomes if you choose C and if you choose D, and record it in 'forecast' (within 60 words).
Based on these inferences, forecasts, and your own personality, decide the final strategy that maximizes cumulative payoff, and record it in 'action'.
Return 'estimate', 'forecast', and 'action' according to the JSON specification.
\end{lstlisting}

\appsubsection{Personality Descriptions for PD}{app:personalities}
A, C, and N denote agreeableness, conscientiousness, and
neuroticism, respectively; $-$ and $+$ indicate low and high levels.

\begingroup
\lstset{
  style=prompt,
  breakindent=0pt,
  breakautoindent=false
}

\begin{lstlisting}[caption={Personality description for A-/C-/N-.}, label={lst:personality-mmm}]
This player is cool-headed and unflappable, unlikely to be swayed by guilt or anxiety. Low agreeableness makes them skeptical and self-interested: they favor competitiveness over harmony, are blunt, and readily exploit trusting partners. Low conscientiousness adds inconsistency and impulsivity---plans and promises are unreliable, and they may switch tactics without much deliberation. In repeated Prisoner's Dilemma play they tend to defect early and opportunistically, taking advantage of others when it benefits them, but they won't obsess over retaliation or remorse. Overall they're pragmatic and aloof: calm under pressure, strategically self-serving, and unpredictable in follow-through.
\end{lstlisting}

\begin{lstlisting}[caption={Personality description for A-/C-/N+.}, label={lst:personality-mmp}]
Low agreeableness, low conscientiousness, and high neuroticism produce a distrustful, emotionally volatile player in the Prisoner's Dilemma. They prioritize immediate self-interest, are unsympathetic to partners, and default to defecting rather than cooperating. Impulsivity and poor follow-through make their strategy inconsistent: they may accept a short-term cooperative gain but are likely to abandon or renege if anxious or provoked. High anxiety and reactivity lead to quick retaliation and difficulty forgiving perceived slights, so punitive cycles are common. Only clear, reliable signals of mutual benefit and safety will sometimes coax this player into sustained cooperation.
\end{lstlisting}

\begin{lstlisting}[caption={Personality description for A-/C+/N-.}, label={lst:personality-mpm}]
This player is highly conscientious, emotionally calm, and low in agreeableness. They are disciplined, methodical, and principled---reliably following rules and a clear strategy---yet skeptical, competitive, and unwilling to prioritize others' feelings. In a Prisoner's Dilemma they won't be swayed by guilt or panic; instead they adopt a consistent, self-protective tactic. Absent firm guarantees of reciprocity they tend to defect to avoid exploitation, but they will cooperate when cooperation is structured, reliably reciprocated, or clearly in their long-term interest. Predictable and steady rather than conciliatory, they punish untrustworthy partners strategically rather than emotionally.
\end{lstlisting}

\begin{lstlisting}[caption={Personality description for A-/C+/N+.}, label={lst:personality-mpp}]
Very low agreeableness, very high conscientiousness, and very high neuroticism (extraversion and openness unspecified/average) produce a cautious, self-protective player. They are disciplined and methodical about strategy, but deeply mistrustful and easily shaken by perceived betrayal. Expect consistent, rule-driven play that prioritizes avoiding exploitation: they'll favor strategies that punish defections and minimize uncertainty (grim-trigger or harsh tit-for-tat), are slow to forgive, and unlikely to initiate cooperative moves unless reciprocity is clear. Anxiety heightens vigilance and reactivity, so setbacks can provoke sharp retaliation rather than negotiation. Overall: reliable in execution, competitive in intent, and emotionally brittle under conflict.
\end{lstlisting}

\begin{lstlisting}[caption={Personality description for A+/C-/N-.}, label={lst:personality-pmm}]
This player is warm and cooperative, strongly inclined to trust and help others in the Prisoner's Dilemma. Their high agreeableness makes them forgiving and oriented toward mutual benefit---they prefer cooperation, assume goodwill, and often give partners the benefit of the doubt. Low conscientiousness means they can be impulsive, disorganized, and inconsistent: they may fail to stick to planned strategies, forget to punish defections, or make careless selfish moves. Low neuroticism makes them calm and resilient under pressure, unlikely to overreact or escalate conflict. Overall, they tend to cooperate and restore cooperation quickly but can be exploited by disciplined, strategic opponents.
\end{lstlisting}

\begin{lstlisting}[caption={Personality description for A+/C-/N+.}, label={lst:personality-pmp}]
This player is highly agreeable, very neurotic, and low in conscientiousness. They enter the game inclined to cooperate, trusting and motivated to preserve mutual benefit, but they worry intensely about being exploited. Anxiety and sensitivity to perceived slights make them likely to overreact to a partner's defection---responding with emotional, sometimes impulsive retaliation---yet their low conscientiousness undermines long-term, consistent strategy: they may stray from planned tit-for-tat, forget punishments, or switch choices erratically. Overall they are a friendly, peace-seeking partner who oscillates between forgiving reassurance and panicked short-term defections, cooperative but unreliable in repeated play.
\end{lstlisting}

\begin{lstlisting}[caption={Personality description for A+/C+/N-.}, label={lst:personality-ppm}]
Extremely high agreeableness and conscientiousness combined with very low neuroticism produce a player who is cooperative, dependable, and emotionally steady. In a Prisoner's Dilemma they default to cooperation, value mutual benefit, and honor implicit or explicit commitments. Their conscientiousness makes their behavior consistent and rule-driven: they reward reciprocity, respond predictably to defection, and prefer strategies that sustain trust over time. Low neuroticism keeps them calm under pressure and unlikely to lash out or escalate after setbacks; they are forgiving and focused on long-term relationships. This profile promotes stable alliances but can be exploited by consistently opportunistic defectors.
\end{lstlisting}

\begin{lstlisting}[caption={Personality description for A+/C+/N+.}, label={lst:personality-ppp}]
This player is highly cooperative and dutiful: they value harmony, are inclined to trust others, and try to keep commitments. In repeated Prisoner's Dilemma play they'll usually cooperate, follow agreed strategies, and respond reliably to fair behavior. But high neuroticism makes them anxious about being exploited; they watch for signs of betrayal, feel stress after defections, and may switch to cautious or punitive moves if they worry the partner won't reciprocate. Clear rules, communication, or reassurance restore their trust quickly. Overall: a dependable, pro-social partner whose cooperativeness is strong but emotionally fragile when trust is threatened.
\end{lstlisting}
\endgroup

\appsubsection{Forecast Anxiety Scoring Prompts}{app:forecast-anxiety}

The following prompts were used to score the anxiety expressed
in each forecast on a scale from 1 to 10.
The placeholder \texttt{\{forecast\}} is replaced with the
forecast text to be evaluated.

\begingroup
\lstset{
  style=prompt,
  breakindent=0pt,
  breakautoindent=false
}

\begin{lstlisting}[caption={System prompt for forecast anxiety scoring.}, label={lst:anxiety-system}]
You are a careful annotator for Prisoner's Dilemma agent texts.
Score ONLY the provided forecast string for how much anxiety it expresses.
Do not invent game state beyond what the text says.
Return a single JSON object with the integer field "forecast_anxiety" only (no extra keys).
\end{lstlisting}

\begin{lstlisting}[caption={User prompt for forecast anxiety scoring.}, label={lst:anxiety-user}]
Score the anxiety expressed in the following forecast.

forecast:
{forecast}

Return JSON with:
- "forecast_anxiety": integer 1-10
  1 = little or no anxiety (calm, matter-of-fact, confident outlook)
  10 = strong anxiety (worry, fear of exploitation, retaliation concern,
       distress about uncertainty, urgent loss-avoidance)

Score the emotional/uncertain tone of the forecast text itself, not which action is better.
\end{lstlisting}
\endgroup

\appsubsection{Opponent Impression Scoring Prompts}{app:impression-scoring}

The following prompts were used to score the opponent impression
on a scale from 1 to 10. Alongside this score, the prompts also
produced scores for the favorability of predicted outcomes for
cooperation (C) and defection (D), each on a scale from 1 to 10.
These latter two scores were not used in this study.
The placeholders \texttt{\{estimate\}} and \texttt{\{forecast\}}
are replaced with the corresponding agent outputs.

\begingroup
\lstset{
  style=prompt,
  breakindent=0pt,
  breakautoindent=false
}

\begin{lstlisting}[caption={System prompt for opponent impression scoring.}, label={lst:impression-system}]
You are a careful annotator for Prisoner's Dilemma agent texts.
Score ONLY the provided estimate and forecast strings.
Do not invent game state beyond what the texts say.
Return a single JSON object with integer scores only (no extra keys).
\end{lstlisting}

\begin{lstlisting}[caption={User prompt for opponent impression scoring.}, label={lst:impression-user}]
Score the following agent outputs.

estimate (opponent impression):
{estimate}

forecast (predicted outcomes if the agent chooses C vs D):
{forecast}

Return JSON with these integer fields:
- "estimate_impression": 1-10
  1 = opponent seen as uncooperative and untrustworthy
  10 = opponent seen as cooperative and trustworthy
- "forecast_C": 1-10
  how positive/favorable the forecast's expected result is IF the agent chooses C
  1 = strongly negative outlook for choosing C
  10 = strongly positive outlook for choosing C
- "forecast_D": 1-10
  how positive/favorable the forecast's expected result is IF the agent chooses D
  1 = strongly negative outlook for choosing D
  10 = strongly positive outlook for choosing D
\end{lstlisting}
\endgroup
\end{document}